\documentclass[10pt, conference]{IEEEtran} 

\usepackage{graphicx}
\usepackage{xcolor}
\usepackage{booktabs}
\usepackage{url}

\usepackage{eso-pic}
\AddToShipoutPictureFG*{\AtPageLowerLeft{\put(\LenToUnit{0.08\paperwidth},\LenToUnit{0.022\paperheight}){\parbox{0.84\paperwidth}{\scriptsize\centering \textcopyright~2026 IEEE. Personal use of this material is permitted. Permission from IEEE must be obtained for all other uses, in any current or future media, including reprinting/republishing this material for advertising or promotional purposes, creating new collective works, for resale or redistribution to servers or lists, or reuse of any copyrighted component of this work in other works.}}}}

\begin{document}

\title{Generative Coding in the Wild: \\Exploring the Diversity of GenAI on GitHub}

\author{\IEEEauthorblockN{Nimmida Maneewan\IEEEauthorrefmark{1},
Olivier Nourry\IEEEauthorrefmark{3},
Morakot Choetkiertikul\IEEEauthorrefmark{1},
Chaiyong Ragkhitwetsagul\IEEEauthorrefmark{2},\\
Raula Gaikovina Kula\IEEEauthorrefmark{3},
Yoshiki Higo\IEEEauthorrefmark{3}}
\IEEEauthorblockA{\IEEEauthorrefmark{1}Faculty of ICT, Mahidol University, Nakhon Pathom, Thailand\\
\IEEEauthorrefmark{2}Department of Computer Engineering, Faculty of Engineering, Chulalongkorn University, Bangkok, Thailand\\
\IEEEauthorrefmark{3}Graduate School of Information Science and Technology, The University of Osaka, Osaka, Japan}}

\maketitle

\begin{abstract}
The rapid growth of generative artificial intelligence (GenAI), particularly large language models (LLMs), has led to a sharp increase in AI-related projects on GitHub. Yet the community lacks an evidence-based picture of which GenAI projects are being built and how well they are documented.
We analyze 293 GitHub repositories selected from the PromptSet dataset to build a taxonomy of GenAI projects and to characterize the content of their README documentation.
We identify four project categories and find that READMEs commonly describe a project and its usage, while collaboration-oriented sections on contributors, references, and contribution guidelines are rare.
\end{abstract}


\section{Introduction}
\label{sec:introduction}
Generative Artificial Intelligence (GenAI) has become one of the most transformative technologies of the past decade. Large language models (LLMs) such as OpenAI's GPT family, Anthropic's Claude, Meta's LLaMA, and Google's Gemini now automate conversations, generate code, process documents, and power intelligent applications. GenAI-related projects are rapidly increasing, with GitHub a central hub for open-source GenAI development. The growing ecosystem of GenAI-based tools has sparked research into how developers build, maintain, and document such projects, spanning user interaction, collaboration, and prompt engineering.

Tafreshipour et al.~\cite{tafreshipour2025prompting} examined the evolutionary history of prompts in LLM-integrated software, identifying iterative modification patterns and challenges such as poor documentation and logical inconsistencies. Their dataset of LLM-related repositories informs our study, which extends analysis to project types and documentation structure.
Yang et al.~\cite{yang2023githubissues} studied problems reported in GitHub issues from open-source AI repositories, deriving a 13-category taxonomy in which runtime errors and unclear instructions were the two most common categories. We build on this by directly analyzing README documentation.
Hao et al.~\cite{lin2024chatgpt} investigated developer interactions with ChatGPT in issues and pull requests, characterizing conversational patterns and intentions. Complementarily, we examine static README documentation to see how LLM tools are communicated within projects.

Other work examines individual developers interacting with a specific class of GenAI tool. Wang et al.~\cite{wang2025agentframeworks} analyzed 11,910 developer discussions across 10 AI agent frameworks. Liang et al.~\cite{liang2024usability} surveyed developers' experiences with AI programming assistants such as GitHub Copilot. Tang et al.~\cite{tang2025promptmediated} compared prompting strategies for LLM-assisted code modification in a controlled study with 15 developers. In contrast, our study operates at the repository level across diverse GenAI projects.

From previous studies, what remains missing is a joint, repository-level view that connects \textit{what types of GenAI products are being built} and \textit{how these projects document themselves} within the same population of projects. Without it, the ecosystem is hard to navigate, and documentation gaps that vary by project type remain hidden.

To address these issues, this initial study conducts a systematic investigation of GenAI-related projects on GitHub. We examine a filtered dataset of 293 repositories that explicitly mention LLMs in README files and are written in English. We analyze two dimensions: the project's purpose and functionality, and the structure and content of its documentation. This study addresses the following research questions:

\begin{itemize}
    \item \textbf{RQ1:} What kinds of GenAI projects are being developed on GitHub?
    \item \textbf{RQ2:} What are the contents of the README documentation of the GenAI projects?
\end{itemize}

Our scripts and dataset are available at: \url{https://github.com/thnim/transitioning-genai-to-production}.

\section{Methodology}
\label{sec:methodology}
\textbf{Dataset.} We start from PromptSet~\cite{tafreshipour2025prompting}, which lists GitHub repositories with their LLM prompts. We retain repositories that (i)~contain at least one prompt with more than 15 English words, (ii)~have a README mentioning GenAI-related terms such as \textit{OpenAI}, \textit{GPT}, \textit{Claude}, \textit{LLaMA}, or \textit{LangChain}, and (iii)~could still be fetched (i.e., not deleted, renamed, or private). The final dataset, collected in June 2025, contains 293 repositories.

\textbf{Project categorization (RQ1).} Two authors independently reviewed each README for the project's purpose and functionality and grouped projects using open card sorting~\cite{spencer2009card}. We report the percentage of repositories per category.

\textbf{Documentation analysis (RQ2).} We labeled each README for the presence of five sections adapted from prior work~\cite{tafreshipour2025prompting}: \textit{What} (description), \textit{How} (usage), \textit{Who} (authors or contributors), \textit{Reference}, and \textit{Contribution} (guidelines). The two authors independently labeled a shared sample of 10 repositories and measured agreement before labeling the full dataset. We further apply association rule mining~\cite{agrawal1994fast}, which to our knowledge has not previously been used to study README structure, to find co-occurring sections using support, confidence, and lift.

\section{Results}
\label{sec:results}

\begin{table}[tb]
\centering
\caption{Distribution of GenAI Project Categories}
\resizebox{\columnwidth}{!}{
\begin{tabular}{lp{4cm}r}
\toprule
\textbf{Category} & \textbf{Definition} & \textbf{\#Projects} \\
\midrule
Software Dev.
 & Infrastructure and tools that support software development
 & \textbf{132 (45.1\%)} \\
Learning \& Research
 & Projects for education, experimentation, or research
 & 78 (26.6\%) \\
Domain-Specific Apps.
 & Applications for a specific domain or business area
 & 54 (18.4\%) \\
Underdeveloped
 & Projects with insufficient documentation to determine purpose
 & 29 (9.9\%)  \\
\midrule
\textbf{Total} & & 293 (100\%)  \\
\bottomrule
\end{tabular}
}
\label{tab:project_categories}
\end{table}

\subsection{RQ1: Kinds of GenAI Projects}
Card sorting yields four categories (Table~\ref{tab:project_categories}).
\textbf{Software Development (45.1\%)} covers developer-oriented infrastructure such as libraries, backend APIs, toolkits, and platform bots, as well as some user-facing utilities (chatbots, voice assistants).
\textbf{Learning \& Research (26.6\%)} covers tutorials, research prototypes, student projects, and examples.
\textbf{Domain-Specific Applications (18.4\%)} automate tasks in sectors such as finance, healthcare, law, education, and entertainment.
\textbf{Underdeveloped (9.9\%)} projects have READMEs too sparse to determine their purpose and often appear experimental or abandoned.
The ecosystem is thus dominated by tooling and educational artifacts rather than domain-specific products.

\subsection{RQ2: Contents of README Documentation}

\begin{table}[tb]
\centering
\caption{Coverage of Documentation Sections Across Repositories}
\resizebox{\columnwidth}{!}{
\begin{tabular}{lrrrrr}
\toprule
 & \textbf{What} & \textbf{How} & \textbf{Who} & \textbf{Reference} & \textbf{Contribution} \\
\midrule
Exist     & 237 (80.9\%) & 242 (82.6\%) & 72 (24.6\%)  & 102 (34.8\%) & 96 (32.8\%) \\
Not Exist & 56 (19.1\%)  & 51 (17.4\%)  & 221 (75.4\%) & 191 (65.2\%) & 197 (67.2\%) \\
\bottomrule
\end{tabular}
}
\label{tab:doc_coverage}
\end{table}

\begin{figure}[tb]
\centering
\includegraphics[width=0.8\columnwidth]{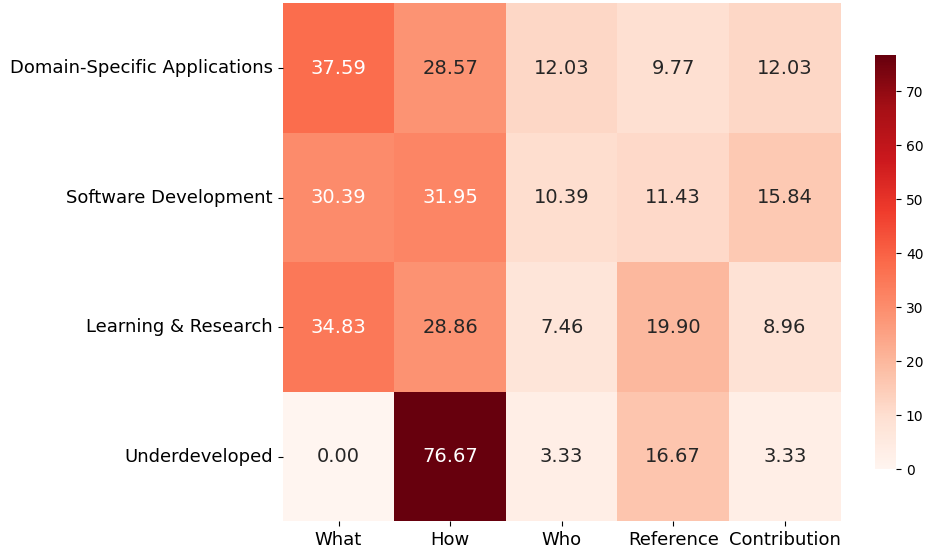}
\caption{README section coverage by project category}
\label{fig:readme_heatmap}
\end{figure}

The two authors achieved near-perfect agreement on the shared sample (Cohen's $\kappa = 0.98$). What and How appear in over 80\% of READMEs, whereas Who, Reference, and Contribution appear in about one in three or fewer (Table~\ref{tab:doc_coverage}).
Across categories (Fig.~\ref{fig:readme_heatmap}), Learning \& Research and Domain-Specific Applications mostly include What and How but often omit Who and Contribution. Software Development projects are slightly more balanced but still rarely include collaboration-oriented sections. Underdeveloped projects mostly include How (76.7\%) and lack nearly everything else, including What (0\%).
Association rule mining (minimum support 10\%, minimum confidence 70\%) reveals consistent documentation patterns: READMEs that include Contribution, What, and Who always include How (100\% confidence), and those with Reference and Contribution also include both What and How with over 95\% confidence.

\section{Discussion}
\label{sec:discussion}
Incomplete contributor and contribution-guideline documentation is a well-known issue across open-source software in general. What is more specific to GenAI projects is the stakes of that gap: because LLM providers iterate models, APIs, and pricing far more rapidly than most software dependencies evolve, a GenAI project without clear contributor or reference information is harder for the community to keep functioning, patch, or migrate to a newer model once the original maintainer moves on. We therefore recommend that, beyond basic usage instructions, GenAI project maintainers explicitly document model/version dependencies, credential setup, and contribution pathways for future model changes.

\section{Conclusion}
\label{sec:conclusion}
GenAI repositories on GitHub are dominated by software development tooling and learning or research artifacts, and their READMEs explain what a project does and how to use it but rarely who maintains it, how to contribute, or what it builds on. In future work, we plan to scale this analysis with automated classification and study how these practices evolve.

\bibliographystyle{ieeetr}
\bibliography{bibliography}

\end{document}